\documentclass[conference]{IEEEtran}
\IEEEoverridecommandlockouts
\usepackage{cite}
\usepackage{amsmath,amssymb,amsfonts}
\usepackage{algorithmic}
\usepackage{graphicx}
\usepackage{textcomp}
\usepackage{xcolor} 
\usepackage[hidelinks]{hyperref} 
\usepackage{multirow}
\usepackage{array}

\def\BibTeX{{\rm B\kern-.05em{\sc i\kern-.025em b}\kern-.08em
    T\kern-.1667em\lower.7ex\hbox{E}\kern-.125emX}}
\begin{document}

\title{A Systematic Study of Dysarthric Speech Recognition across Etiologies and Severity Levels
}  

\author{Elias Naske$^{\star}$, Ling Sun$^{\star}$, Benjamin Glidden, Shuju Shi \\
\textit{Indiana University Bloomington} \\
Bloomington, IN, USA \\
\{enaske, ls44, bglidden, shi16\}@iu.edu
}

\maketitle

\begingroup
\renewcommand{\thefootnote}{*}
\footnotetext{These authors contibributed equally.}
\endgroup

\begin{abstract}
Automatic speech recognition (ASR) has achieved remarkable accuracy on typical speech. However, performance degrades substantially for speakers with motor speech disorders. This performance gap directly limits the assistive and downstream applications where ASR is needed most. In this work, we present a systematic study of ASR for dysarthric speech using the Speech Accessibility Project dataset, which contains speech from five etiologies: amyotrophic lateral sclerosis (ALS), cerebral palsy, Down syndrome, Parkinson's disease, and stroke. We evaluate two architectures, Token-and-Duration Transducers (TDT) and RNN-Transducers (RNNT), under both low-rank adaptation and full fine-tuning, augmented with multi-task learning over etiology and predicted severity labels to capture different populations alongside speech intelligibility and naturalness. Our best system achieves a word error rate (WER) of 15.54\%, representing a 31.8\% relative reduction from the 22.78\% pre-trained baseline. Beyond benchmark performance, we conduct a detailed error analysis across disorder etiologies and severity levels, examining WER with and without disfluencies, frequent confusion pairs, insertion and deletion errors, as well as performance degradation on typical speech. These analyses provide diagnostic insight into how different approaches generalize across speaker populations, illuminating practical directions for future work on accessible ASR.
\end{abstract}


\section{Introduction} 

Dysarthria is a motor speech disorder caused by neuromuscular impairment affecting the strength, speed, and coordination of the articulatory musculature \cite{darley1969differential, qian2023survey}, which imposes profound articulatory challenges for daily communication. This mismatch between dysarthric speech and typical training data degrades the performance of state-of-the-art Automatic Speech Recognition (ASR) systems \cite{de2019impact, liu2021recent, violeta2022investigating, almadhor2023e2e, zheng2025interspeech}, motivating sustained research into dysarthric ASR as an accessibility technology \cite{qian2023survey, bhat2025speech}. A growing body of work has consequently focused on dysarthric ASR, spanning corpus construction \cite{kim2008dysarthric, rudzicz2012torgo}, self-supervised representation learning \cite{hernandez2022cross, hu2024self, violeta2022investigating}, and acoustic model adaptation \cite{geng2022speaker, baskar2022speaker, wang2024enhancing, qian2023survey}.

Early benchmarking work on dysarthric ASR, anchored by the UA-Speech \cite{UASpeech} and TORGO \cite{rudzicz2012torgo} corpora, exposed persistent challenges: limited speaker counts, isolated-word tasks, and a single etiology focus. More recent efforts have leveraged self-supervised learning (SSL) foundation models -- including wav2vec 2.0 \cite{hernandez2022cross}, HuBERT \cite{hu2024self}, and Whisper \cite{rathod2023whisper, singh2024whisper} -- and examined the effectiveness of large-scale pretraining over conventional acoustic features \cite{violeta2022investigating, liu2021recent}. A parallel line of work addresses data scarcity through speaker adaptation \cite{geng2022speaker, baskar2022speaker, wang2024enhancing}, data augmentation \cite{bhat2022twostage, geng2022investigation}, and multi-task learning \cite{yeo2023multitask, joshy2023multitask}. Despite these advances, pretrained models trained on typical speech do not automatically generalize to impaired speech \cite{violeta2022investigating, almadhor2023e2e, zheng2025interspeech}, and performance remains substantially degraded under severe dysarthria or speaker mismatch \cite{almadhor2023e2e}, particularly across heterogeneous clinical populations. Critically, most existing work evaluates on single-etiology corpora, leaving open how adaptation strategies generalize across the clinically heterogeneous populations that characterize real-world dysarthric speech.


The present study uses the Speech Accessibility Project (SAP) dataset \cite{zheng2025interspeech}, which includes speech from five etiology groups: amyotrophic lateral sclerosis (ALS), cerebral palsy (CP), Down syndrome (DS), Parkinson's disease (PD), and stroke, covering conditions that collectively account for a large share of acquired and congenital dysarthria \cite{duffy2012motor}. Different neurological substrates produce distinct dysarthric profiles: hypokinetic dysarthria in PD, mixed spastic-flaccid dysarthria in ALS, unilateral upper motor neuron (UUMN) dysarthria commonly after stroke, and spastic patterns in CP \cite{darley1969differential, duffy2012motor}. DS, though less commonly characterized in ASR literature, involves hypotonia and structural differences producing speech with reduced intelligibility and atypical prosody \cite{jones2019auditory}. Although etiology does not map one-to-one onto speech phenotype, the SAP dataset stands out because it combines etiological diversity, large-scale speech data, and clinically meaningful annotations, including etiology and severity labels. In SAP, severity reflects both the overall intelligibility of speech \cite{weismer1992acoustic} and the degree to which speech calls attention to itself because of unusual characteristics. These annotations make the dataset especially valuable as a testbed for evaluating ASR model performance and for using computational methods to analyze how dysarthric speech characteristics vary across clinical groups and severity levels.



Our contribution is a systematic comparison of modeling strategies for dysarthric ASR using the SAP dataset. We evaluate Token-and-Duration Transducers (TDT) and RNN-Transducers (RNNT) \cite{tdt-ref} under Low-Rank Adaptation (LoRA) \cite{hu2022lora}, full fine-tuning, multi-task learning \cite{yeo2023multitask}, and speed perturbation augmentation \cite{bhat2022twostage}. Our best system, which combines full fine-tuning, multi-task learning conditioned on severity, and speed perturbation, achieves a word error rate (WER) of 15.54\%, representing a 31.8\% relative reduction from the 22.78\% pretrained baseline. Critically, etiology- and severity-stratified analysis reveals that these overall gains mask substantial variation across clinical subgroups: a finding with direct implications for equitable ASR deployment. 

\section{Methodology} 
\subsection{Datasets} 
We fine-tune and evaluate our models on the SAP dataset \cite{hasegawa-johnson2024sap}, which consists of 1,500 hours of speech from 999 participants diagnosed with one of five conditions: ALS, CP, DS, PD, and stroke. Table \ref{tab:n-speakers} shows the distributions of speakers for each etiology across the train, dev, and test partitions.

\begin{table}[htbp]
    \centering
\caption{Number of speakers per etiology and dataset partition.}
\label{tab:n-speakers}
    \begin{tabular}{lcc}\hline
 Etiology& Train  \& Dev&Test\\\hline
         ALS&  196& 66\\
         Cerebral Palsy&  195& 58\\
         Down Syndrome&  165& 32\\
         Parkinson's Disease&  346& 13\\
         Stroke&  97& 24\\ \hline 
    \end{tabular}
\end{table}

The utterances in the dataset belong to one of three categories: read aloud speech; free speaking sections, where the speakers were asked to give a response to an open-ended question; and speech commands targeted at voice-assisted technology, e.g., wake words like ``Hey, Siri", or instructions like ``Navigate to CVS".
Each utterance features two reference transcriptions: one with disfluency annotations (e.g., false starts, stuttering, phrase repetitions), and one without.

We additionally evaluate the models on LibriSpeech \textit{test-clean} to assess whether dysarthric-speech adaptation preserves general ASR performance on non-dysarthric read speech \cite{panayotov2015librispeech}. LibriSpeech is a large-scale English ASR corpus consisting of approximately 1,000 hours of 16-kHz read speech derived from public-domain LibriVox audiobooks. The corpus is segmented and aligned at the utterance level and is widely used for ASR training and evaluation.

\subsection{Audio Preprocessing}
A common limitation of long-form audio training data -- such as utterances from the free speaking sections -- is that they are too large to fit into GPU memory.
To address this, we first trim periods of silence from the beginning and end of the audio, then segment the remainder into chunks of at most 15 seconds, splitting on word boundaries determined through forced alignment using Qwen3-ASR\footnote{https://huggingface.co/Qwen/Qwen3-ForcedAligner-0.6B} \cite{shi2026qwen3asr}. 

Additionally, we perform data augmentation in the form of speed perturbation with a random factor between 0.9 and 1.1 in order to help models adjust to the greater temporal variability of dysarthric speech \cite{qian2023survey}. 

\subsection{Pseudo-Label Annotation}
Although the SAP dataset contains qualitative human annotations for naturalness and intelligibility, only about 3\% of the utterances are labeled. For these annotated utterances, the human severity label is calculated as the mean of the intelligibility and naturalness scores, scored on a 1–7 scale where 1 indicates very natural/intelligible and 7 indicates very unnatural/unintelligible. To overcome this data scarcity, we follow \cite{bae2026something} to generate pseudo-severity labels for the full dataset. Using their $\tau=100$ setting, our generated pseudo-labels achieve a Pearson correlation against the available human ground truth of $r=0.72$ on the training set and $r=0.74$ on the dev set, matching the performance reported in \cite{bae2026something}. These pseudo-labels allow us to scale our severity-level analyses across the entire dataset, capturing utterances and speakers for whom manual annotations are unavailable.

\begin{table}[htbp]
\centering
\caption{Distribution of synthetic severity labels in the Training and Dev partitions by etiology.}
\label{tab:combined_synth_severity_by_etiology}
\begin{tabular}{lrrrr}
\hline
Etiology & N utts & Mean & SD & Median \\
\hline
\multicolumn{5}{c}{\textit{Train}} \\\hline
ALS                 & 33,251  & 2.87 & 1.08 & 2.64 \\
Cerebral Palsy       & 44,012  & 3.12 & 1.19 & 2.99 \\
Down Syndrome        & 42,539  & 2.99 & 0.95 & 2.91 \\
Parkinson's Disease & 101,950 & 2.33 & 1.00 & 2.09 \\
Stroke              & 21,258  & 2.78 & 1.13 & 2.58 \\
\hline
\multicolumn{5}{c}{\textit{Dev}} \\\hline
ALS                 & 10,232  & 3.05 & 1.11 & 2.88 \\
Cerebral Palsy       & 11,472  & 3.33 & 1.14 & 3.26 \\
Down Syndrome        & 7,719   & 3.06 & 0.93 & 2.99 \\
Parkinson's Disease & 14,543  & 2.33 & 1.00 & 2.09 \\
Stroke              & 3,963   & 2.74 & 1.25 & 2.44 \\
\hline
\end{tabular}
\end{table}

Synthetic severity labels exhibit consistent distributional trends across etiologies (Table~\ref{tab:combined_synth_severity_by_etiology}). The train partition (243,010 utterances) has an overall mean severity of 2.65, where PD anchors the low end (2.33) and CP represents the highest mean severity (3.12). The dev partition (47,929 utterances) closely mirrors this pattern with a slightly higher overall mean of 2.84. In both subsets, PD maintains the lowest severity (2.33 in both) and CP the highest (3.33 in dev set), while ALS, DS, and stroke consistently occupy the intermediate tiers. 

These differences are important for interpreting etiology-level WER, since groups with higher average synthetic severity may also be expected to show higher recognition error independent of etiology-specific model behavior.


\subsection{Model Architecture}
We examine the performance of two state-of-the-art ASR models from Nvidia's Parakeet family:
`parakeet-tdt-0.6b-v2`\footnote{\href{https://huggingface.co/nvidia/parakeet-tdt-0.6b-v2}{https://huggingface.co/nvidia/parakeet-tdt-0.6b-v2}} (TDT) and `parakeet-rnnt-0.6b`\footnote{\href{https://huggingface.co/nvidia/parakeet-rnnt-0.6b}{https://huggingface.co/nvidia/parakeet-rnnt-0.6b}} (RNNT).
RNNT is a transducer model using the FastConformer architecture, an optimized version of a Conformer with 8x depthwise-separable convolutional downsampling \cite{rekesh2023fastconformer}.
TDT extends RNNT by jointly predicting tokens and their duration \cite{xu2023tdt}.
These models were chosen due to their high ASR performance on typical speech as demonstrated on the Hugging Face OpenASR leaderboard, where, at the time of writing, TDT stands as the highest-performing non-LLM open-weight model \cite{hf-asr}.


  





\subsection{Model Adaptation}
We consider three approaches to model fine-tuning:
Full fine-tuning (FFT), parameter-efficient fine-tuning using low rank adaptation (LoRA), and full fine-tuning with multi-task learning (MTL).
For LoRA, we apply adapters with $r=16$, $\alpha=32$, and 5\% dropout to all linear layers and freeze the remaining parameters.
For MTL, we use etiology and synthetic severity level labels as auxiliary prediction targets to condition the model on etiology-specific and severity-related variability.
To predict the auxiliary task label, we feed the audio's encoded representation through a 2-layer bidirectional LSTM followed by channel-wise adaptive average pooling, and linear layers.
When using the severity labels for the auxiliary prediction task, we add a sigmoid activation layer and calculate the loss using the mean-squared error, rescaling the severity labels to fit the 0.0 to 1.0 range output by the sigmoid function.
When training on the etiology labels, we use cross-entropy loss instead.
The MTL loss is combined with the ASR loss as follows to yield the total loss:
\begin{equation}
    \mathcal{L}_{total} = 0.9 \mathcal{L}_{ASR} + 0.1 \mathcal{L}_{MTL}
\end{equation}


All models are trained using Nvidia's NeMo toolkit \cite{nemo} on an A100 GPU.
We train for 5 epochs on the reference transcripts without disfluency using a learning rate of $5e-5$ and a batch size of 16, while keeping the remaining hyperparameters the same as they were for the pretrained model.

\subsection{Evaluation}

Models are evaluated using utterance-macro WER. In accordance with the evaluation setup of the SAP challenge, the metrics are calculated for both references -- i.e., with and without disfluency annotations -- and for each utterance, the lower figure between the references is chosen \cite{sapc2}. In addition to performance across the whole dataset, we also compare performance per etiology and severity level, as well as substitution, deletion, and insertion errors. As utterance-level information for the test set is not publicly available for the duration of the SAP challenge, we are only able to perform these finer-grained evaluations on the dev set. 
 
\section{Results and Discussion}\label{sec:results} 



\subsection{Pretrained Model Performance}

While, compared to the TDT model, the RNNT model demonstrated superior WER performance on the LibriSpeech dataset (TDT: 1.94\%, RNNT: 1.84\%; Table~\ref{tab:baseline}), results from the SAP dataset revealed the opposite trend; the TDT model outperformed the RNNT model both overall (TDT: 22.78\%, RNNT: 24.05\%; Table~\ref{tab:baseline}) and across all etiology groups (Table~\ref{tab:etiology_baseline}). 

The better performance on LibriSpeech for RNNT was driven by fewer substitutions and deletions, although RNNT produced slightly more insertions. The two models showed broadly similar error profiles, with many substitutions involving spelling variants, proper-name variants, or short function-word confusions, such as \textit{a}/\textit{the}, \textit{an}/\textit{and}, and \textit{and}/\textit{in}. Insertions were rare for both models and were similarly dominated by short function words such as \textit{the}, \textit{a}, \textit{any}, \textit{to}, and \textit{i}. Overall, the LibriSpeech errors were sparse and primarily reflected orthographic variants, rare names, and minor function-word confusions.


\begin{table}[htbp]
\caption{WER (\%) for TDT and RNNT Models. SAP denotes test-set performance; +Disfl. and -Disfl. denote dev-set performance with and without disfluencies, respectively.}
\label{tab:baseline}
\centering
\begin{tabular}{p{0.13\columnwidth}p{0.1\columnwidth}p{0.1\columnwidth}p{0.1\columnwidth}p{0.1\columnwidth}}
\hline
Model & Libri. & SAP & +Disfl. & -Disfl. \\
\hline
TDT  & 1.94 & \textbf{22.78} & \textbf{32.56} & \textbf{33.16} \\
RNNT & \textbf{1.84} & 24.05 & 33.86 & 34.11 \\
\hline
\end{tabular}
\end{table}


Evaluating against the disfluency-inclusive reference produced slightly lower macro WER than the cleaned reference, a counterintuitive result explained by normalization artifacts. For example, the disfluency-inclusive reference ``\textit{define con k define k con condolas condalis condali condi}'' corresponds to only ``\textit{define}'' in the cleaned reference. The same hypothesis, ``\textit{define con define condol condylist condylite con con d}'', gave 70\% WER with the disfluency-inclusive reference but 800\% WER with the cleaned reference. 

Nevertheless, the two scoring conditions showed similar substitution patterns, with common substitutions involving function-word or short-word confusions such as \textit{the}/\textit{a}, \textit{this}/\textit{the}, \textit{is}/\textit{was}, and \textit{in}/\textit{and}. The insertion profile was also similar across references, with frequent insertions of function words such as \textit{the}, \textit{a}, \textit{is}, and \textit{to}. The main reference-dependent difference was in deletion errors: under the disfluency-inclusive reference, both models frequently failed to produce partial repetitions, short repeated words, fillers, and partial-word fragments. These included ordinary short words such as \textit{i}, \textit{a}, and \textit{the}, as well as fragment-like tokens such as \textit{s}, \textit{m}, \textit{w}, \textit{t}, \textit{k}, \textit{f}, and \textit{l}.

To validate the etiology-level analysis that follows, we conducted speaker-level mixed-effects models across all evaluated systems. Etiology was significantly associated with WER in every system ($\eta^2 = 0.18$--$0.28$; $\chi^2(40)=425.3$, $p<10^{-65}$), and the broad difficulty structure reported below held consistently despite a significant etiology-by-system interaction. These results indicate that although group-level WER can obscure speaker-level heterogeneity, etiology nonetheless constitutes a reliable population-level stratification variable.

Consistent with the severity distribution within the dev set, the PD group had the lowest baseline WER for both architectures, with 10.6\% for TDT and 12.4\% for RNNT (Table~\ref{tab:etiology_baseline}). CP, which had the highest mean synthetic severity in the dev partition (3.33; Table~\ref{tab:combined_synth_severity_by_etiology}), was also the most difficult etiology group, with WERs of 54.6\% for TDT and 54.8\% for RNNT. 

\begin{table}[htbp]
\centering
\caption{TDT and RNNT error profiles by etiology on the Dev partition using ref1. WER is utterance-macro WER (\%). Substitution (S), deletion (D), and insertion (I) are also reported (all \%).}
\begin{tabular}{llrrrrr}
\hline
Etiology & Model & N utts & WER & S & D & I \\
\hline
\multirow{2}{*}{Parkinson's Disease}
& TDT  & \multirow{2}{*}{14,543} & \textbf{10.6} & \textbf{6.3} & \textbf{2.5} & \textbf{1.8} \\
& RNNT &                         & 12.4           & 7.5           & 3.0           & 1.9 \\

\multirow{2}{*}{ALS}
& TDT  & \multirow{2}{*}{10,232} & \textbf{28.3} & 17.6          & \textbf{5.4} & 5.3 \\
& RNNT &                         & 30.2           & \textbf{16.8} & 8.7          & \textbf{4.7} \\

\multirow{2}{*}{Stroke}
& TDT  & \multirow{2}{*}{3,963}  & \textbf{38.3} & \textbf{22.8} & \textbf{8.3} & 7.2 \\
& RNNT &                         & 40.7           & 23.1          & 10.5         & \textbf{7.1} \\

\multirow{2}{*}{Down Syndrome}
& TDT  & \multirow{2}{*}{7,719}  & \textbf{43.9} & \textbf{28.9} & \textbf{8.3} & 6.7 \\
& RNNT &                         & 44.5           & 29.3          & 9.2          & \textbf{6.0} \\

\multirow{2}{*}{Cerebral Palsy}
& TDT  & \multirow{2}{*}{11,472} & \textbf{54.6} & 32.1          & \textbf{12.7} & 9.8 \\
& RNNT &                         & 54.8           & \textbf{31.7} & 15.5          & \textbf{7.6} \\
\hline
\end{tabular}
\label{tab:etiology_baseline}
\end{table}






However, severity alone does not fully determine the etiology-level ranking. ALS had a higher mean synthetic severity than stroke in the dev partition, but stroke produced substantially higher WER than ALS for both architectures. This discrepancy suggests that etiology-specific speech characteristics, rather than just severity scores, drive recognition difficulty. This is corroborated by a mixed-effects analysis treating speaker as a random effect: adding etiology to a model containing severity and system significantly improved fit ($\chi^2(4)=26.59$, $p=2.4\times10^{-5}$), while severity remained significant after accounting for etiology ($\chi^2(1)=6.27$, $p=0.012$), indicating that the two variables provide complementary information about recognition difficulty. Notably, this etiology-level ranking remained stable across model architectures and persisted whether evaluating against reference transcripts with or without disfluency annotations.


The word-level alignment analysis reveals that the five etiologies split into two distinct error profiles: temporal-alignment-dominated deficit in PD and ALS, and global acoustic instabilities in stroke, DS, and CP. PD shows the lowest overall degradation, with errors mainly limited to sparse substitutions of complex words (e.g., \textit{glycerine/nitroglycerin}). ALS shows a higher overall error rate, but failures remain concentrated in short, context-poor tokens (e.g., \textit{hey}/\textit{a}) or ambiguous boundaries (e.g., \textit{time}/\textit{bedtime}). One possible explanation is that ALS represents a mixed spastic-flaccid motor execution deficit, leaving linguistic planning intact, the vocal tract follows slow but structurally predictable trajectories. 

In contrast, stroke, DS, and CP more often distort or delete core content words. Despite its milder severity rating, stroke shows a sharp rise in substitutions and deletions, likely reflecting interactions among UUMN dysarthria, apraxic planning deficits, and aphasic restarts, which disrupt frame alignment and cause target-word confusions (e.g., \textit{call}/\textit{called}/\textit{cole}, \textit{listening}/\textit{listing}). DS has elevated substitutions, plausibly linked to hypotonia, forward tongue posture, and reduced articulatory precision, yielding segment collapses such as \textit{call}/\textit{car}/\textit{carl}. CP is the most challenging cohort, where abnormal tone, involuntary movement, and impaired respiratory or vocal-tract control produce dense substitution clusters (e.g., \textit{my}/\textit{are}/\textit{i}) and high deletions, indicating truncated acoustic cues below model detection thresholds.

Although the etiology ranking was shared by TDT and RNNT, the two models differed in their error-type balance (Table~\ref{tab:etiology_baseline}). RNNT was generally more deletion-heavy and less insertion-heavy than TDT, especially for ALS and CP. This suggests that the etiology-level difficulty pattern is robust across architectures, but the models differ in how that difficulty is expressed: RNNT more often omits reference material, while TDT more often produces extra short-word insertions.
    
\subsection{LoRA versus Full Fine-tuning}


Compared to the baseline TDT model, both LoRA and FFT show large improvements on the SAP data (Table~\ref{tab:TDT_LoRA_FFT}). Of the two methods, FFT produced stronger results, with larger WER improvements for the more difficult etiologies (PD: -6.4\%; ALS: -19.4\%; stroke: -22.5\%; DS: -26.7\%; CP: -35.3\%). Notably, stroke and DS improve more despite fewer training utterances, suggesting the gains reflect reduced acoustic-domain mismatch rather than dataset size alone. 

\begin{table}[htbp]
\caption{WER (\%) for LoRA and FFT TDT Models. SAP denotes test-set performance; +Disfl. and -Disfl. denote dev set performance with and without disfluencies, respectively.}
\label{tab:TDT_LoRA_FFT}
\centering
\begin{tabular}{p{0.13\columnwidth}p{0.1\columnwidth}p{0.1\columnwidth}p{0.1\columnwidth}p{0.1\columnwidth}}
\hline
Model & Libri. & SAP & +Disfl. & -Disfl. \\
\hline
LoRA & 4.09 & 17.95 & 15.58 & 16.71\\
FFT & \textbf{4.04} & \textbf{15.66} & \textbf{11.86} & \textbf{13.07} \\
\hline
\end{tabular}
\end{table}

Meanwhile, LoRA and FFT both degraded typical-speech performance on LibriSpeech test-clean.
While we initially expected LoRA to show less degradation on typical speech compared to FFT (under the assumption that the prior's frozen backbone should remain closer to the pretrained distribution), both approaches produced comparable performance, with FFT actually showing a marginally lower WER than LoRA.

For TDT, the small FFT advantage came from fewer substitutions (error count, LoRA: 1,569; FFT: 1,541) and deletions (LoRA: 202; FFT: 194). For RNNT, it came mainly from fewer substitutions (LoRA: 2,157; FFT: 2,101), despite a higher deletion count (LoRA: 427; FFT: 454). The stronger contrast is architectural rather than adaptation-method-specific: TDT degradation was mainly substitution- and insertion-driven, whereas RNNT degradation was more deletion-heavy, especially for short words.

While some of this degradation reflected surface normalization changes, especially number, ordinal, and contraction formatting, the more informative non-formatting change was a large increase in short-word insertions. After adaptation, both architectures frequently inserted words such as \textit{i}, \textit{do}, \textit{it}, \textit{can}, \textit{you}, \textit{that}, \textit{did}, \textit{he}, \textit{there}, \textit{we}, and \textit{will}, suggesting that adaptation to the dysarthric domain increased the models’ tendency to hallucinate short auxiliary or conversational words on typical read speech. Substitution errors also increased, although many remained ordinary LibriSpeech-style confusions involving function words, names, or near-neighbor lexical forms, such as \textit{a}/\textit{the}, \textit{an}/\textit{and}, \textit{o}/\textit{of}, and \textit{wylder}/\textit{wilder}.

As shown in Table~\ref{tab:tdt_lora_fft_ref1_etiology_errors}, FFT preserves LoRA’s broad error profile while reducing error frequency across all etiologies. The largest gains come from substitution reductions, especially in CP, DS, and stroke. At the word level, FFT often converts nonsensical acoustic guesses into more plausible lexical sequences. For example, for the DS utterance “Ronald McDonald's Fun House”, the baseline output “Roman Dino Frontouse” becomes “Romance Diner Front house”, showing improved lexical structure despite remaining semantic errors.

Deletions also decrease for every group, most notably in CP, while insertions show smaller but consistent reductions across etiologies. This is important for CP and stroke, where abnormal tone, impaired respiratory control, or apraxic timing disruptions may weaken or fragment acoustic cues. After FFT, short wake-word examples such as “Hey Facebook” and “Hey Google” are decoded correctly, suggesting improved tolerance to timing pauses and degraded acoustic frames.

\begin{table}[htbp]
\centering
\caption{TDT LoRA and FFT error profiles by etiology on the Dev partition using ref1. WER is utterance-macro WER (\%). Substitution (S), deletion (D), and insertion (I) are also reported (all \%).}
\label{tab:tdt_lora_fft_ref1_etiology_errors}
\begin{tabular}{llrrrrr}
\hline
Etiology & Model & N utts & WER & S & D & I \\
\hline
\multirow{2}{*}{Parkinson's Disease}
& LoRA & \multirow{2}{*}{14,543} & 5.4 & 3.2 & 1.0 & 1.1 \\
& FFT  &                         & \textbf{4.2} & \textbf{2.3} & \textbf{0.9} & \textbf{0.9} \\

\multirow{2}{*}{ALS}
& LoRA & \multirow{2}{*}{10,232} & 12.2 & 8.2 & 2.0 & 1.9 \\
& FFT  &                         & \textbf{8.9} & \textbf{5.9} & \textbf{1.5} & \textbf{1.5} \\

\multirow{2}{*}{Stroke}
& LoRA & \multirow{2}{*}{3,963}  & 20.2 & 13.9 & 3.0 & 3.3 \\
& FFT  &                         & \textbf{15.8} & \textbf{10.7} & \textbf{2.5} & \textbf{2.5} \\

\multirow{2}{*}{Down Syndrome}
& LoRA & \multirow{2}{*}{7,719}  & 21.7 & 13.9 & 5.0 & 2.8 \\
& FFT  &                         & \textbf{17.2} & \textbf{10.6} & \textbf{4.2} & \textbf{2.4} \\

\multirow{2}{*}{Cerebral Palsy}
& LoRA & \multirow{2}{*}{11,472} & 25.8 & 16.7 & 5.6 & 3.5 \\
& FFT  &                         & \textbf{19.3} & \textbf{12.3} & \textbf{3.8} & \textbf{3.1} \\
\hline
\end{tabular}
\end{table}






Overall, these trends indicate that zero-shot models are limited less by command vocabulary than by pathology-driven acoustic and temporal mismatch; FFT narrows this mismatch by adapting the model to more variable speech cues.


\begin{table}[htbp]
\caption{WER (\%) for LoRA and FFT RNNT Models. SAP denotes test-set performance; +Disfl. and -Disfl. denote dev-set performance with and without disfluencies, respectively.}
\label{tab:RNNT_LoRA_FFT}
\centering
\begin{tabular}{p{0.13\columnwidth}p{0.1\columnwidth}p{0.1\columnwidth}p{0.1\columnwidth}p{0.1\columnwidth}}
\hline
Model & Libri. & SAP & +Disfl. & -Disfl. \\
\hline
LoRA & 4.10 & 19.80 & 18.75 &  19.41 \\
FFT & \textbf{4.00} & \textbf{17.46} & \textbf{14.09} & \textbf{14.61}\\
\hline
\end{tabular}
\end{table}

RNNT shows the same pattern: FFT outperforms LoRA across all etiologies (Table~\ref{tab:RNNT_LoRA_FFT}), with the largest gains for the hardest groups, most notably CP (Table~\ref{tab:rnnt_lora_fft_ref1_etiology_macro_errors}).
\begin{table}[htbp]
\centering
\caption{RNNT LoRA and FFT error profiles by etiology on the Dev partition using ref1. WER is utterance-macro WER (\%). Substitution (S), deletion (D), and insertion (I) are also reported (all \%).}
\label{tab:rnnt_lora_fft_ref1_etiology_macro_errors}
\begin{tabular}{llrrrrr}
\hline
Etiology & Model & N utts & WER & S & D & I \\
\hline
\multirow{2}{*}{Parkinson's Disease}
& LoRA & \multirow{2}{*}{14,543} & 8.1 & 4.1 & \textbf{3.1} & 0.9 \\
& FFT  &                         & \textbf{6.4} & \textbf{2.5} & 3.2 & \textbf{0.7} \\

\multirow{2}{*}{ALS}
& LoRA & \multirow{2}{*}{10,232} & 15.5 & 8.6 & 5.1 & 1.8 \\
& FFT  &                         & \textbf{11.3} & \textbf{5.7} & \textbf{4.5} & \textbf{1.1} \\

\multirow{2}{*}{Stroke}
& LoRA & \multirow{2}{*}{3,963} & 23.8 & 14.1 & 6.7 & 3.0 \\
& FFT  &                        & \textbf{17.7} & \textbf{10.0} & \textbf{5.9} & \textbf{1.8} \\

\multirow{2}{*}{Down Syndrome}
& LoRA & \multirow{2}{*}{7,719} & 25.4 & 14.8 & 8.0 & 2.6 \\
& FFT  &                        & \textbf{19.3} & \textbf{9.8} & \textbf{7.8} & \textbf{1.6} \\

\multirow{2}{*}{Cerebral Palsy}
& LoRA & \multirow{2}{*}{11,472} & 29.0 & 17.0 & 9.3 & 2.6 \\
& FFT  &                         & \textbf{21.6} & \textbf{11.2} & \textbf{8.2} & \textbf{2.3} \\
\hline
\end{tabular}
\end{table}






As shown in Table~\ref{tab:rnnt_lora_fft_ref1_etiology_macro_errors}, RNNT FFT improves over LoRA mainly by reducing substitutions, with smaller reductions in insertions and generally lower deletion rates across most etiologies. The largest substitution reductions occur in the more difficult groups (CP, DS, and ALS), insertions also decrease consistently, and deletion rates are lower for most etiologies, including CP and stroke, although PD shows a small increase. The remaining FFT substitutions include function-word confusions such as \textit{the}/\textit{a} and \textit{and}/\textit{in}, but also command or task-word confusions such as \textit{off}/\textit{up} and \textit{off}/\textit{on}. These suggest that, similar to TDT, FFT reduces the frequency of lexical misrecognition for RNNT but does not remove the same broad error families.

\subsection{Multi-Task Learning Effect} 
 The preceding sections establish that TDT provided stronger dysarthric-speech ASR than RNNT and full fine-tuning consistently outperformed LoRA. Therefore, we evaluate multi-task learning (MTL) on the TDT full-fine-tuned system, using TDT-FFT as the relevant baseline. We tested two auxiliary objectives: etiology prediction and severity prediction. 


\begin{table}[htbp]
\caption{WER (\%) for MTL with Etiology and Severity with TDT Architecture. SAP denotes test-set performance; +Disfl. and -Disfl. denote dev-set performance with and without disfluencies, respectively.}
\label{tab:TDT_MTL}
\centering
\begin{tabular}{p{0.13\columnwidth}p{0.1\columnwidth}p{0.1\columnwidth}p{0.1\columnwidth}p{0.1\columnwidth}}
\hline
Model & Libri. & SAP & +Disfl. & -Disfl. \\
\hline
FFT & \textbf{4.04} & \textbf{15.66} & 11.86 & 13.07 \\
MTL-E & 4.06 & 15.90 & 11.90 & 12.96 \\
MTL-S & 4.05 & \textbf{15.54} & \textbf{11.71} & \textbf{12.90}\\
\hline
\end{tabular}
\end{table}

Overall, MTL with severity labels shows top performance on the SAP dataset, whereas the FFT baseline maintains a marginal edge on the LibriSpeech dataset (Table~\ref{tab:TDT_MTL}). In contrast, MTL with etiology proves less effective; it underperforms compared to the FFT and MTL with severity labels. These trends suggest that auxiliary signals capturing continuous clinical speech characteristics (severity) provide a more potent optimization signal for the model than discrete categorical classifications (etiology).

\begin{figure}[htbp]
\centerline{\includegraphics[width=\columnwidth]{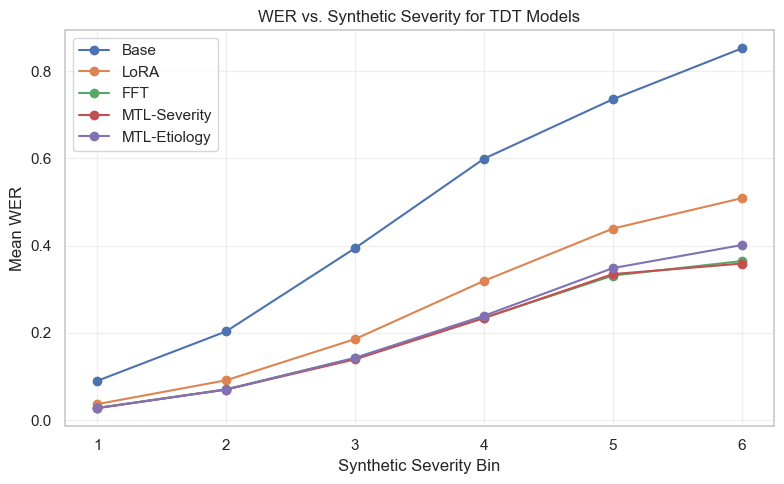}}
\caption{Mean WER per binned synthetic severity for each experiment with the TDT architecture.}
\label{fig:severity_wer}
\end{figure}

Accordingly, Fig~\ref{fig:severity_wer} shows that WER increased monotonically with severity for all systems, suggesting that severity remained a strong determinant of recognition difficulty. The baseline model rose from 9.0\% WER in severity bin 1 to 85.2\% in bin 6, while LoRA substantially reduced WER across all bins, from 3.7\% to 50.9\%. FFT produced a further reduction, with WER ranging from 2.8\% in bin 1 to 36.5\% in bin 6. The two multi-task models were generally comparable to full fine-tuning. 
However, etiology-label MTL degraded in the highest severity bins, reaching 34.9\% in bin 5 and 40.1\% in bin 6, compared with 33.2\% and 36.5\% for FFT and 33.5\% and 35.9\% for severity-label MTL. 





\begin{table}[htbp]
\centering
\caption{TDT full fine-tuning (TDT-FFT), multi-task learning with etiology labels (MTL-E), and multi-task learning with severity labels (MTL-S) error profiles by etiology on the Dev partition using ref1. WER is utterance-macro WER (\%). Substitution (S), deletion (D), and insertion (I) are also reported (all \%).}
\label{tab:tdt_fft_mtl_ref1_etiology_macro_errors}
\begin{tabular}{llrrrrr}
\hline
Etiology & Model & N utts & WER & S & D & I \\
\hline
\multirow{3}{*}{Parkinson's Disease}
& TDT-FFT & \multirow{3}{*}{14,543} & 4.2 & 2.3 & 0.9 & 0.9 \\
& MTL-E   &                         & 4.3 & 2.4 & 1.0 & \textbf{0.9} \\
& MTL-S   &                         & \textbf{4.1} & \textbf{2.3} & \textbf{0.9} & 0.9 \\
\hline
\multirow{3}{*}{ALS}
& TDT-FFT & \multirow{3}{*}{10,232} & 8.9 & 5.9 & \textbf{1.5} & 1.5 \\
& MTL-E   &                         & 8.8 & \textbf{5.5} & 1.9 & \textbf{1.3} \\
& MTL-S   &                         & \textbf{8.7} & 5.8 & 1.5 & 1.3 \\
\hline
\multirow{3}{*}{Stroke}
& TDT-FFT & \multirow{3}{*}{3,963} & 15.8 & 10.7 & \textbf{2.5} & 2.5 \\
& MTL-E   &                        & \textbf{15.6} & \textbf{10.3} & 3.2 & \textbf{2.1} \\
& MTL-S   &                        & 15.8 & 10.6 & 2.8 & 2.4 \\
\hline
\multirow{3}{*}{Down Syndrome}
& TDT-FFT & \multirow{3}{*}{7,719} & 17.2 & 10.6 & \textbf{4.2} & 2.4 \\
& MTL-E   &                        & 17.3 & 10.7 & 4.4 & \textbf{2.1} \\
& MTL-S   &                        & \textbf{17.2} & \textbf{10.6} & 4.3 & 2.3 \\
\hline
\multirow{3}{*}{Cerebral Palsy}
& TDT-FFT & \multirow{3}{*}{11,472} & 19.3 & 12.3 & \textbf{3.8} & 3.1 \\
& MTL-E   &                         & 19.5 & \textbf{11.9} & 4.7 & 2.9 \\
& MTL-S   &                         & \textbf{18.9} & 12.0 & 4.1 & \textbf{2.9} \\
\hline
\end{tabular}
\end{table}

As shown in Table~\ref{tab:tdt_fft_mtl_ref1_etiology_macro_errors}, both MTL variants produced only marginal changes relative to TDT-FFT. MTL-S gave the lowest WER for PD, ALS, DS, and CP, whereas for stroke, \mbox{MTL-E} was slightly lower than both TDT-FFT and \mbox{MTL-S}. 
The component error profiles were also highly similar: MTL-E slightly reduced substitutions in ALS, stroke, and CP, but it increased deletions in these same groups. MTL-S showed a more balanced pattern, with small WER reductions but little change in the relative distribution of substitutions, deletions, and insertions. The remaining errors belonged to the same broad families as FFT, including function-word confusions such as \textit{the}/\textit{a}, and \textit{and}/\textit{in}, word boundary ambiguities such as \textit{guestroom}/\textit{room}, \textit{man}/\textit{spiderman},  as well as common command-word confusions \textit{off}/\textit{up}, \textit{what}/\textit{how}, and \textit{check}/\textit{take}. Thus, MTL did not qualitatively change the model’s error profile. Instead, it produced a small stabilization effect, with MTL-S giving the most consistent WER-level improvement while preserving the same FFT-level error structure.

Additionally, for the auxiliary severity prediction task, the prediction achieved a mean squared error (MSE) of 1.53 and a Pearson correlation coefficient (PCC) of 0.48 with the reference severity labels. 
The predicted scores are comparable in correlation to several reference quality assessment systems (e.g., PCC of 0.278 for DNSMOS \cite{reddy2021dnsmos} and 0.499 for UTMOS \cite{saeki2022utmos} on the SAP dataset \cite{bae2026something}.) Importantly, adding this auxiliary objective did not damage ASR performance, as the MTL model maintained essentially the same WER as the ASR-only full fine-tuned system (Table~\ref{tab:TDT_MTL}). This suggests that the model can learn a clinically relevant severity representation alongside the transcription objective, providing auxiliary supervision without sacrificing recognition accuracy.

Moreover, speed perturbation produced a modest but favorable effect:  SAP test WER decreased from 15.66\% to 15.54\%, with LibriSpeech test-clean WER remaining stable. 
Improvements were observed for ALS, CP, PD, and stroke, although DS showed a smaller increase. We therefore select MTL-S with speed perturbation as our best model.






\section{Conclusion and Limitations}

This paper presented a systematic comparison of modeling strategies for dysarthric ASR using the SAP dataset. We compared two pretrained architectures, TDT and RNNT, and evaluated LoRA, FFT, MTL, and speed perturbation. Our best system, combining MTL with speed perturbation, achieved a WER of 15.54\%, a 31.8\% relative reduction from the 22.78\% pretrained baseline. Our etiology- and severity-level analyses showed that improvements were not uniform across speaker groups: more challenging etiologies benefited more from adaptation, while remaining errors often reflected persistent substitution, deletion, and insertion patterns. This supports a more nuanced conclusion: etiology does not uniquely determine recognition difficulty, and substantial within-group variability remains.
However, etiology captures statistically meaningful differences beyond severity and is associated with differences in both recognition difficulty and error behavior, with direct implications for etiology-aware dysarthric ASR development.

We also showed that clinically relevant auxiliary supervision can be added without damaging ASR performance. The multi-task model maintained essentially the same WER as the ASR-only FFT system while producing severity predictions with a moderate linear association with human severity labels. These predictions were competitive with several baseline dysarthric speech quality assessment systems, such as DNSMOS \cite{reddy2021dnsmos} and UTMOS \cite{saeki2022utmos}, as reported by \cite{bae2026something}. However, the severity prediction performance remains insufficient for standalone clinical assessment and should be interpreted only as an auxiliary modeling signal. 
More broadly, our analysis is limited by the available SAP annotations and by the fact that etiology is only an imperfect proxy for speech phenotype. Future work should incorporate finer-grained clinical, perceptual, and acoustic measures, and should further address the tradeoff between dysarthric-domain adaptation and preservation of typical-speech ASR performance.



\section*{Acknowledgment}
This research was supported in part by Lilly Endowment, Inc., through its support for the Indiana University Pervasive Technology Institute.

\newpage
\section*{AI-Generated Content Disclosure}
We acknowledge the use of generative AI tools, including ChatGPT, Claude, and Gemini, for manuscript language editing and idea organization. These tools were also utilized as coding aids to support data analysis and plotting for the experimental evaluations presented in section~\ref{sec:results}. All underlying theoretical analysis, experimental designs, and interpretation of findings were exclusively developed and verified by the authors.

\bibliographystyle{IEEEtran}
\bibliography{refs}

@article{darley1969differential,
  title={Differential diagnostic patterns of dysarthria},
  author={Darley, Frederic L and Aronson, Arnold E and Brown, Joe R},
  journal={Journal of speech and hearing research},
  volume={12},
  number={2},
  pages={246--269},
  year={1969},
  publisher={American Speech-Language-Hearing Association}
}

@article{qian2023survey,
  title={A survey of automatic speech recognition for dysarthric speech},
  author={Qian, Zhaopeng and Xiao, Kejing},
  journal={Electronics},
  volume={12},
  number={20},
  pages={4278},
  year={2023},
  publisher={MDPI}
}

@article{de2019impact,
  title={On the impact of dysarthric speech on contemporary {ASR} cloud platforms},
  author={De Russis, Luigi and Corno, Fulvio},
  journal={Journal of Reliable Intelligent Environments},
  volume={5},
  number={3},
  pages={163--172},
  year={2019},
  publisher={Springer}
}

@inproceedings{zheng2025interspeech,
  title     = {{The Interspeech 2025 Speech Accessibility Project Challenge}},
  author    = {Xiuwen Zheng and Bornali Phukon and Jonghwan Na and Ed Cutrell and Kyu J. Han and Mark Hasegawa-Johnson and Pan-Pan Jiang and Aadhrik Kuila and Colin Lea and Bob MacDonald and Gautam Mantena and Venkatesh Ravichandran and Leda Sari and Katrin Tomanek and Chang D. Yoo and Chris Zwilling},
  year      = {2025},
  booktitle = {{Interspeech 2025}},
  pages     = {3269--3273},
  doi       = {10.21437/Interspeech.2025-566},
  issn      = {2958-1796},
}

@article{hu2024self,
  title={Self-supervised {ASR} models and features for dysarthric and elderly speech recognition},
  author={Hu, Shujie and Xie, Xurong and Geng, Mengzhe and Jin, Zengrui and Deng, Jiajun and Li, Guinan and Wang, Yi and Cui, Mingyu and Wang, Tianzi and Meng, Helen and others},
  journal={IEEE/ACM Transactions on Audio, Speech, and Language Processing},
  volume={32},
  pages={3561--3575},
  year={2024},
  publisher={IEEE}
}

@article{almadhor2023e2e,
  title={{E2E-DASR}: End-to-end deep learning-based dysarthric automatic speech recognition},
  author={Almadhor, Ahmad and Irfan, Rizwana and Gao, Jiechao and Saleem, Nasir and Rauf, Hafiz Tayyab and Kadry, Seifedine},
  journal={Expert Systems with Applications},
  volume={222},
  pages={119797},
  year={2023},
  publisher={Elsevier}
}

@article{liu2021recent,
  title={Recent progress in the CUHK dysarthric speech recognition system},
  author={Liu, Shansong and Geng, Mengzhe and Hu, Shoukang and Xie, Xurong and Cui, Mingyu and Yu, Jianwei and Liu, Xunying and Meng, Helen},
  journal={IEEE/ACM Transactions on Audio, Speech, and Language Processing},
  volume={29},
  pages={2267--2281},
  year={2021},
  publisher={IEEE}
}

@article{bhat2025speech,
  title={Speech technology for automatic recognition and assessment of dysarthric speech: An overview},
  author={Bhat, Chitralekha and Strik, Helmer},
  journal={Journal of Speech, Language, and Hearing Research},
  volume={68},
  number={2},
  pages={547--577},
  year={2025},
  publisher={American Speech-Language-Hearing Association}
}

@article{violeta2022investigating,
  title={Investigating self-supervised pretraining frameworks for pathological speech recognition},
  author={Violeta, Lester Phillip and Huang, Wen-Chin and Toda, Tomoki},
  journal={arXiv preprint arXiv:2203.15431},
  year={2022}
}

@inproceedings{hernandez2022cross,
  title     = {{Cross-lingual Self-Supervised Speech Representations for Improved Dysarthric Speech Recognition}},
  author    = {Abner Hernandez and Paula Andrea Pérez-Toro and Elmar Noeth and Juan Rafael Orozco-Arroyave and Andreas Maier and Seung Hee Yang},
  year      = {2022},
  booktitle = {{Interspeech 2022}},
  pages     = {51--55},
  doi       = {10.21437/Interspeech.2022-10674},
  issn      = {2958-1796},
}

@inproceedings{kim2008dysarthric,
  title={Dysarthric speech database for universal access research.},
  author={Kim, Heejin and Hasegawa-Johnson, Mark and Perlman, Adrienne and Gunderson, Jon R and Huang, Thomas S and Watkin, Kenneth L and Frame, Simone and others},
  booktitle={Interspeech},
  volume={2008},
  pages={1741--1744},
  year={2008}
}

@article{rudzicz2012torgo,
  title={The TORGO database of acoustic and articulatory speech from speakers with dysarthria},
  author={Rudzicz, Frank and Namasivayam, Aravind Kumar and Wolff, Talya},
  journal={Language resources and evaluation},
  volume={46},
  number={4},
  pages={523--541},
  year={2012},
  publisher={Springer}
}

@article{geng2022speaker,
  title={Speaker adaptation using spectro-temporal deep features for dysarthric and elderly speech recognition},
  author={Geng, Mengzhe and Xie, Xurong and Ye, Zi and Wang, Tianzi and Li, Guinan and Hu, Shujie and Liu, Xunying and Meng, Helen},
  journal={IEEE/ACM Transactions on Audio, Speech, and Language Processing},
  volume={30},
  pages={2597--2611},
  year={2022},
  publisher={IEEE}
}

@article{geng2022investigation,
  title={Investigation of data augmentation techniques for disordered speech recognition},
  author={Geng, Mengzhe and Xie, Xurong and Liu, Shansong and Yu, Jianwei and Hu, Shoukang and Liu, Xunying and Meng, Helen},
  journal={arXiv preprint arXiv:2201.05562},
  year={2022}
}

@inproceedings{yeo2023multitask,
  title={Automatic severity classification of dysarthric speech by using self-supervised model with multi-task learning},
  author={Yeo, Eun Jung and Choi, Kwanghee and Kim, Sunhee and Chung, Minhwa},
  booktitle={ICASSP 2023-2023 IEEE International Conference on Acoustics, Speech and Signal Processing (ICASSP)},
  pages={1--5},
  year={2023},
  organization={IEEE}
}

@article{joshy2023multitask,
  title={Dysarthria severity classification using multi-head attention and multi-task learning},
  author={Joshy, Amlu Anna and Rajan, Rajeev},
  journal={Speech Communication},
  volume={147},
  pages={1--11},
  year={2023},
  publisher={Elsevier}
}

@inproceedings{baskar2022speaker,
  title     = {{Speaker adaptation for Wav2vec2 based dysarthric ASR}},
  author    = {Murali Karthick Baskar and Tim Herzig and Diana Nguyen and Mireia Diez and Tim Polzehl and Lukas Burget and Jan Černocký},
  year      = {2022},
  booktitle = {{Interspeech 2022}},
  pages     = {3403--3407},
  doi       = {10.21437/Interspeech.2022-10896},
  issn      = {2958-1796},
}

@inproceedings{wang2024enhancing,
  title     = {{Enhancing Dysarthric Speech Recognition for Unseen Speakers via Prototype-Based Adaptation}},
  author    = {Shiyao Wang and Shiwan Zhao and Jiaming Zhou and Aobo Kong and Yong Qin},
  year      = {2024},
  booktitle = {{Interspeech 2024}},
  pages     = {1305--1309},
  doi       = {10.21437/Interspeech.2024-1360},
  issn      = {2958-1796},
}

@article{bae2026something,
  title={Something from Nothing: Data Augmentation for Robust Severity Level Estimation of Dysarthric Speech},
  author={Bae, Jaesung and Zheng, Xiuwen and Kim, Minje and Yoo, Chang D and Hasegawa-Johnson, Mark},
  journal={arXiv preprint arXiv:2603.15988},
  year={2026}
}

@inproceedings{reddy2021dnsmos,
  title={DNSMOS: A non-intrusive perceptual objective speech quality metric to evaluate noise suppressors},
  author={Reddy, Chandan KA and Gopal, Vishak and Cutler, Ross},
  booktitle={ICASSP 2021-2021 IEEE International Conference on Acoustics, Speech and Signal Processing (ICASSP)},
  pages={6493--6497},
  year={2021},
  organization={IEEE}
}

@inproceedings{saeki2022utmos,
  title     = {{UTMOS: UTokyo-SaruLab System for VoiceMOS Challenge 2022}},
  author    = {Takaaki Saeki and Detai Xin and Wataru Nakata and Tomoki Koriyama and Shinnosuke Takamichi and Hiroshi Saruwatari},
  year      = {2022},
  booktitle = {{Interspeech 2022}},
  pages     = {4521--4525},
  doi       = {10.21437/Interspeech.2022-439},
  issn      = {2958-1796},
}

@article{hasegawa-johnson2024sap,
  author  = {Hasegawa-Johnson, Mark and Zheng, Xiuwen and Kim, Heejin and Mendes, Clarion and Dickinson, Meg and Hege, Erik and Zwilling, Chris and Channell, Marie Moore and Mattie, Laura and Hodges, Heather and Ramig, Lorraine and Bellard, Mary and Shebanek, Mike and Sar{\i}, Leda and Kalgaonkar, Kaustubh and Frerichs, David and Bigham, Jeffrey P. and Findlater, Leah and Lea, Colin and Herrlinger, Sarah and Korn, Peter and Abou-Zahra, Shadi and Heywood, Rus and Tomanek, Katrin and MacDonald, Bob},
  title   = {{Community-Supported Shared Infrastructure in Support of Speech Accessibility}},
  journal = {{Journal of Speech, Language, and Hearing Research}},
  volume  = {67},
  number  = {11},
  pages   = {4162--4175},
  year    = {2024},
  doi     = {10.1044/2024_JSLHR-24-00122}
}

@inproceedings{panayotov2015librispeech,
  author={Panayotov, Vassil and Chen, Guoguo and Povey, Daniel and Khudanpur, Sanjeev},
  booktitle={2015 IEEE International Conference on Acoustics, Speech and Signal Processing (ICASSP)}, 
  title={Librispeech: An {ASR} corpus based on public domain audio books}, 
  year={2015},
  volume={},
  number={},
  pages={5206-5210},
  doi={10.1109/ICASSP.2015.7178964}}

@misc{shi2026qwen3asr,
      title={Qwen3-{ASR} Technical Report}, 
      author={Xian Shi and Xiong Wang and Zhifang Guo and Yongqi Wang and Pei Zhang and Xinyu Zhang and Zishan Guo and Hongkun Hao and Yu Xi and Baosong Yang and Jin Xu and Jingren Zhou and Junyang Lin},
      year={2026},
      eprint={2601.21337},
      archivePrefix={arXiv},
      primaryClass={cs.CL},
      url={https://arxiv.org/abs/2601.21337}, 
}

@misc{nemo,
    author = {Harper, Eric and Majumdar, Somshubra and Kuchaiev, Oleksii and Jason, Li and Zhang, Yang and Bakhturina, Evelina and Noroozi, Vahid and Subramanian, Sandeep and Nithin, Koluguri and Jocelyn, Huang and Jia, Fei and Balam, Jagadeesh and Yang, Xuesong and Livne, Micha and Dong, Yi and Naren, Sean and Ginsburg, Boris},
    title = {{NeMo: a toolkit for Conversational AI and Large Language Models}},
    url = {https://github.com/NVIDIA/NeMo}
}

@misc{hf-asr,
      title={Open {ASR} Leaderboard: Towards Reproducible and Transparent Multilingual and Long-Form Speech Recognition Evaluation}, 
      author={Vaibhav Srivastav and Steven Zheng and Eric Bezzam and Eustache Le Bihan and Nithin Koluguri and Piotr Żelasko and Somshubra Majumdar and Adel Moumen and Sanchit Gandhi},
      year={2026},
      eprint={2510.06961},
      archivePrefix={arXiv},
      primaryClass={cs.CL},
      url={https://arxiv.org/abs/2510.06961}, 
}

@inproceedings{rekesh2023fastconformer,
  author={Rekesh, Dima and Koluguri, Nithin Rao and Kriman, Samuel and Majumdar, Somshubra and Noroozi, Vahid and Huang, He and Hrinchuk, Oleksii and Puvvada, Krishna and Kumar, Ankur and Balam, Jagadeesh and Ginsburg, Boris},
  booktitle={2023 IEEE Automatic Speech Recognition and Understanding Workshop (ASRU)}, 
  title={Fast Conformer With Linearly Scalable Attention For Efficient Speech Recognition}, 
  year={2023},
  volume={},
  number={},
  pages={1-8},
  doi={10.1109/ASRU57964.2023.10389701}}

@InProceedings{xu2023tdt,
  title = 	 {Efficient Sequence Transduction by Jointly Predicting Tokens and Durations},
  author =       {Xu, Hainan and Jia, Fei and Majumdar, Somshubra and Huang, He and Watanabe, Shinji and Ginsburg, Boris},
  booktitle = 	 {Proceedings of the 40th International Conference on Machine Learning},
  pages = 	 {38462--38484},
  year = 	 {2023},
  editor = 	 {Krause, Andreas and Brunskill, Emma and Cho, Kyunghyun and Engelhardt, Barbara and Sabato, Sivan and Scarlett, Jonathan},
  volume = 	 {202},
  series = 	 {Proceedings of Machine Learning Research},
  month = 	 {23--29 Jul},
  publisher =    {PMLR},
  url = 	 {https://proceedings.mlr.press/v202/xu23g.html},
}

@misc{sapc2,
  author = {{Speech Accessibility Project}},
  title = {Speech Accessibilty Project Challenge 2},
  url = {https://xiuwenz2.github.io/SAPC2-website/},
  year = {2026},
  retrieved = {6/28/2026}
}

@inproceedings{rathod2023whisper,
  title={Transfer learning using whisper for dysarthric automatic speech recognition},
  author={Rathod, Siddharth and Charola, Monil and Patil, Hemant A},
  booktitle={International conference on speech and computer},
  pages={579--589},
  year={2023},
  organization={Springer}
}

@inproceedings{singh2024whisper,
  title={A Comprehensive Performance Evaluation of Whisper Models in Dysarthric Speech Recognition},
  author={Singh, Satwinder and Zhong, Zihan and Wang, Qianli and Mendes, Clarion and Hasegawa-Johnson, Mark and Abdulla, Waleed and Shahamiri, Seyed Reza},
  booktitle={International Conference on Neural Information Processing},
  pages={75--90},
  year={2024},
  organization={Springer}
}

@inproceedings{bhat2022twostage,
  title={Improved {ASR} Performance for Dysarthric Speech Using Two-stage Data Augmentation},
  author={Bhat, Chitralekha and Panda, Ashish and Strik, Helmer},
  booktitle={Proc. Interspeech 2022},
  pages={46--50},
  year={2022}
}

@book{duffy2012motor,
  title={Motor speech disorders: Substrates, differential diagnosis, and management},
  author={Duffy, Joseph R},
  year={2012},
  publisher={Elsevier Health Sciences}
}

@article{weismer1992acoustic,
  title={Acoustic and perceptual approaches to the study of intelligibility},
  author={Weismer, Gary and Martin, R and Kent, RD},
  journal={Intelligibility in speech disorders},
  pages={67--118},
  year={1992}
}

@inproceedings{tdt-ref,
  title={Efficient sequence transduction by jointly predicting tokens and durations},
  author={Xu, Hainan and Jia, Fei and Majumdar, Somshubra and Huang, He and Watanabe, Shinji and Ginsburg, Boris},
  booktitle={International Conference on Machine Learning},
  pages={38462--38484},
  year={2023},
  organization={PMLR}
}

@article{hu2022lora,
  title={Lora: Low-rank adaptation of large language models.},
  author={Hu, Edward J and Shen, Yelong and Wallis, Phillip and Allen-Zhu, Zeyuan and Li, Yuanzhi and Wang, Shean and Wang, Liang and Chen, Weizhu and others},
  journal={Iclr},
  volume={1},
  number={2},
  pages={3},
  year={2022}
}

@misc{UASpeech,
    doi = {10.21227/f9tc-ab45},
    url = {https://dx.doi.org/10.21227/f9tc-ab45},
    author = {Heejin Kim and Mark Hasegawa Johnson and Jonathan Gunderson and Adrienne Perlman and Thomas Huang and Kenneth Watkin and Simone Frame and Harsh Vardhan Sharma and Xi Zhou},
    publisher = {IEEE Dataport},
    title = {{UASpeech}},
    year = {2023} 
}

@article{jones2019auditory,
  title={Auditory-perceptual speech features in children with Down syndrome},
  author={Jones, Harrison N and Crisp, Kelly D and Kuchibhatla, Maragatha and Mahler, Leslie and Risoli Jr, Thomas and Jones, Carlee W and Kishnani, Priya},
  journal={American Journal on Intellectual and Developmental Disabilities},
  volume={124},
  number={4},
  pages={324--338},
  year={2019},
  publisher={Taylor \& Francis}
}

\end{document}